\pdfoutput=1
\documentclass[twocol]{ametsocV6.1}

\usepackage{url}
\usepackage[utf8]{inputenc}
\usepackage[T1]{fontenc}
\usepackage{booktabs}
\usepackage{multirow}
\usepackage{array}
\usepackage{graphicx}
\usepackage{float}
\usepackage[stable]{footmisc}
\usepackage{enumitem}
\usepackage{amsmath}
\usepackage{amssymb}
\usepackage{mathtools}

\usepackage{amsthm}
\usepackage{amsfonts}
\usepackage{bm}
\usepackage{siunitx}
\usepackage{makecell}
\usepackage{xcolor}
\providecommand{\doi}[1]{\url{https://doi.org/#1}}
\usepackage{tikz}
\definecolor{orcidlogocol}{HTML}{A6CE39}
\newcommand{\orcidlogo}{\raisebox{-0.15ex}{\tikz[baseline]{\fill[orcidlogocol]
  (0,0.5ex) circle (0.75ex); \node[white,inner sep=0,font=\fontsize{3.6}{3.6}\selectfont\bfseries\sffamily]
  at (0,0.5ex) {iD};}}}
\newcommand{\orcidlink}[1]{\pdfstartlink attr{/Border[0 0 0]}
  user{/Subtype/Link/A<</Type/Action/S/URI/URI(https://orcid.org/#1)>>}%
  \orcidlogo\pdfendlink}
\usepackage[hidelinks]{hyperref}

\graphicspath{{figures/}}
\makeatletter
\renewcommand\p@subsection{\thesection}
\renewcommand\p@subsubsection{\thesection\thesubsection}
\newcommand{\appsec}[3]{\appendix[#1]\appendixtitle{#2}%
  \def\@currentlabel{Appendix #1}\label{#3}%
  \renewcommand\p@subsection{Appendix #1}%
  \renewcommand\p@subsubsection{Appendix #1\thesubsection}%
  \def\theHfigure{#1.\arabic{figure}}\def\theHtable{#1.\arabic{table}}%
  \def\theHequation{#1.\arabic{equation}}\def\theHsubsection{#1.\arabic{subsection}}}
\makeatother

\newcommand{\dfn}[1]{\textbf{\emph{#1}}}
\newcommand{\ntot}{N_{\mathrm{tot}}}
\newcommand{\Mtot}{M_{\mathrm{tot}}}
\newcommand{\zN}{z_{\mathrm{N}}}
\newcommand{\zM}{z_{\mathrm{M}}}
\newcommand{\Mbar}{\bar{m}}
\newcommand{\EE}{\mathbb{E}}
\newcommand{\RR}{\mathbb{R}}
\newcommand{\KL}{\mathrm{KL}}

\title{Generating Particle-Resolved Aerosol Populations from Linear Latent Embeddings and Partial Observations}

\authors{Matthew West\aff{a}\,\orcidlink{0000-0002-7605-0050}
  and Nicole Riemer\aff{b}\,\orcidlink{0000-0002-3220-3457}\correspondingauthor{Nicole Riemer, nriemer@illinois.edu}}

\affiliation{\aff{a}{Department of Mechanical Science and Engineering, University of Illinois Urbana-Champaign, Urbana, Illinois, USA}\\
\aff{b}{Department of Climate, Meteorology and Atmospheric Sciences, University of Illinois Urbana-Champaign, Urbana, Illinois, USA}}

\abstract{
  Many properties of atmospheric aerosols depend on how the chemical
  species are distributed among the particles. However, an aerosol is
  usually known only through a compact summary, such as the tracers of
  a large-scale model or a measured size distribution and bulk
  composition. Here we present generative AeroMELD, which generates
  weighted computational particles from such information. It builds on
  AeroMELD, which represents a particle population by a small number
  of learned variables that are averages over its particles. Because
  averages mix linearly, a host model can transport these variables as
  tracers. Generative AeroMELD averages over both number-weighted and
  mass-weighted particles, so that the variables also represent the
  few large particles that hold most of the mass. A decoder generates
  particles from the variables. A second model generates an ensemble
  of populations from partial observations. We evaluate the method on
  held-out scenarios of particle-resolved simulations. With 34
  tracers, the generated particles reproduce CCN activity, optical
  properties, immersion freezing and the size-resolved composition as
  accurately as a direct prediction of these properties from the
  tracers. They also reproduce the mixing-state index, although it was
  not used in training. From SMPS- and ACSM-like observations, the
  generated ensembles reconstruct the number distribution and CCN
  activity closely. Absorption and the amount of dust remain
  uncertain, because these observations do not constrain black carbon
  or coarse particles. The generated populations can initialize
  particle-resolved models and provide aerosol properties that were
  not chosen in advance. Ensembles generated from measurements show
  which properties those measurements leave uncertain.}

\begin{document}

\maketitle
\lhead{\color{gray}This Work has been submitted to \textit{Artificial Intelligence for the Earth Systems}. Copyright in this Work may be transferred without further notice.}

\statement
How aerosols form clouds and absorb sunlight depends on how chemical
species are distributed among the individual particles. However,
weather and climate models and common instruments describe an aerosol
by only a few summary quantities. We develop a machine-learning method
that generates the particles from such quantities, either from a few
variables that a model can transport or from common aerosol
measurements. The generated particles reproduce the cloud-forming
ability and light scattering of the original populations closely, and
any other particle property can be calculated from them. When the
method starts from measurements, it also estimates how uncertain the
result is, which shows what the measurements do not determine. The
generated populations can also start simulations that track individual
particles.

\section{Introduction}
\label{sec:intro}

The climate effects of atmospheric aerosol particles depend on their
size and composition, and also on their mixing state, that is, on how
the chemical species are distributed among the individual particles.
The mixing state determines which particles activate as cloud
droplets, how much coatings enhance the absorption of black carbon,
and how many particles can nucleate ice \citep{Poeschl2005,
  Mcfiggans2006, Hoose2012, Riemer2019, Ching2017, Fierce2016,
  Tang2026}. Three-dimensional models usually represent the aerosol
with modal or sectional schemes \citep{gelbard1980sectional,
  Whitby1997, Binkowski1995, Vignati2004, Bauer2008}. Within each mode
or bin the particles are assumed to be internally mixed, so these
schemes prescribe the mixing state rather than resolve it.

Particle-resolved models such as PartMC-MOSAIC \citep{Riemer2009,
  Zaveri2008, Zaveri2010} avoid this assumption, because they
represent the mixing state explicitly with thousands to hundreds of
thousands of computational particles per population. They have long
been used in box and plume simulations, and WRF-PartMC now runs them
in regional simulations \citep{Curtis2017, Curtis2024}.

In most situations, however, the particles are not known, and an
aerosol is described only by a compact summary. We consider two such
situations. In the first, a model transports a few tracers in each
grid cell. A particle-resolved model that is started from such a
model, or nested in it, needs particle populations as initial
conditions, as boundary conditions and as emissions. These
populations are usually built from a few lognormal modes with assumed
compositions, so they have the simplified mixing state that the
particle-resolved model is designed to avoid. Particles are also
needed to compute an aerosol property that was not chosen as an
output when the model was run.

In the second situation, instruments measure a few quantities of the
whole population, such as a number size distribution from a scanning
mobility particle sizer (SMPS) and the bulk mass concentrations of a
few species from an aerosol chemical speciation monitor (ACSM)
\citep{wiedensohler2012mobility, ng2011aerosol}. Many different
populations are consistent with such measurements. A closure study,
which compares a property computed from the measurements with the
measured property, must therefore assume a mixing state
\citep{Mcfiggans2006, Riemer2019}. In both situations, a method is
needed that converts the compact information into particle
populations, including their mixing state, and that shows which
properties of the population the information does not determine.

AeroMELD \citep{saleh2026aeromeld} provides a compact state for the
first situation. It represents a population by its total number
concentration and by the number-weighted average of learned
per-particle features. Because these latent variables are averages
over the particles, the latent state of a mixture of two populations
is the number-weighted average of their latent states, and dilution
leaves the latent variables unchanged. Emissions, dilution and
transport can therefore be applied to the latent variables in the same
way as to any other tracer \citep{curtis2026wrfaeromeld}, and
coagulation has been learned in the latent space
\citep{tang2026coagulation}. However, the AeroMELD decoder maps the
latent state only to a fixed set of diagnostics, so it cannot be used
to initialize a particle-resolved model. For the second situation,
earlier conditional generative models reconstructed binned aerosol states from SMPS- and
ACSM-like observations \citep{saleh2025generative,
  saleh2025reconstructingaerosolstatepartial}. Binned size--composition
distributions, however, do not resolve the mixing state within each
bin.

\begin{figure*}
  \centering
  \includegraphics[width=\textwidth]{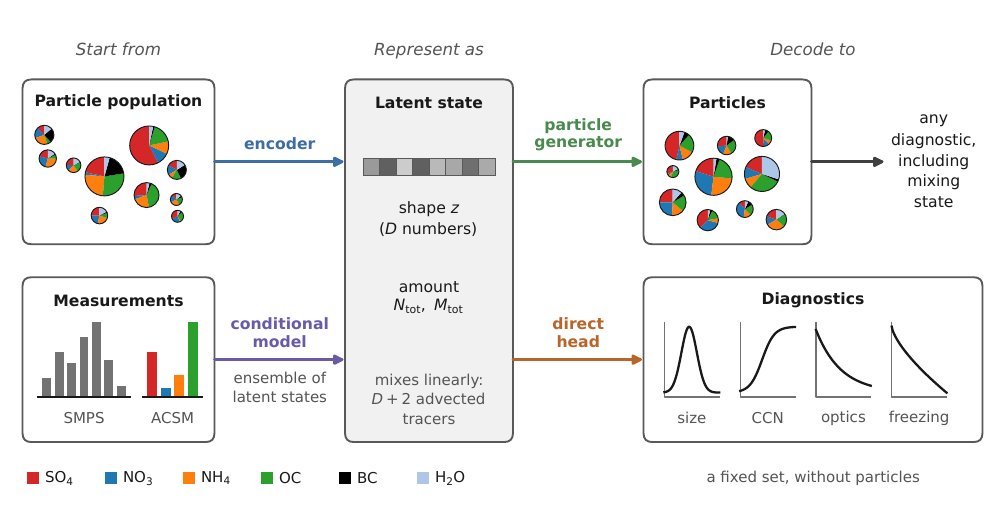}
  \caption{Overview of generative AeroMELD. The latent state consists
    of $D$ numbers that describe the shape of a population, together
    with its total number concentration $\ntot$ and total mass
    concentration $\Mtot$, and a host model can advect it as $D+2$
    tracers. The latent state is obtained from a particle population
    by the encoder, or from measurements, such as those of an SMPS and
    an ACSM, by a conditional model that gives an ensemble of latent
    states. It is decoded by the particle generator into a population
    of particles, from which any diagnostic can be computed, or by the
    direct head into a fixed set of diagnostics. Particles are drawn
    as pies of their species mass fractions.}
  \label{fig:overview}
\end{figure*}

In this paper we present \dfn{generative AeroMELD}, which generates
populations of weighted computational particles from a latent state
of the AeroMELD type (Figure~\ref{fig:overview}). The latent state can
be obtained in two ways. When a particle population is available, for
example in a particle-resolved simulation, an encoder computes its
latent state, which a host model can then advect. When only partial
observations are available, a conditional model generates an ensemble
of latent states that are consistent with the observations, and the
spread of the ensemble shows which properties the observations
determine. The latent state can also be decoded in two ways. The particle generator decodes
it into a population of particles. This population can be used as
input to a particle-resolved model, and any diagnostic can be computed
from it, including ones that were not chosen in advance, such as the
mixing-state index $\chi$ \citep{riemer2013mixing}.
The direct head decodes the latent state into a fixed set of
diagnostics without generating particles, at a much lower cost. Both
decoders are trained together with the encoder.

Because the particles of a population have no natural order,
generating a population is similar to generating a point cloud
\citep{yang2019pointflow}, and the encoder is an average of learned
per-particle features, as in Deep Sets \citep{zaheer2017deep}. Two
properties of aerosol populations determine the design of generative
AeroMELD. First, many particles contain none of some
species. A particle of bare dust, for example, contains no sulfate,
and a continuous probability density cannot represent such zero
masses. We therefore predict which species a particle contains, and we
generate the masses of the present species by conditional flow
matching \citep{lipman2023flow, liu2023flow}. Second, most of the
number is in many small particles, but most of the mass is in a few
large ones. We therefore add to the encoder a second branch that
averages over mass-weighted particles, and the latent state is
advected together with both the total number and the total mass
concentration. The particle generator generates number- and
mass-weighted particles and combines them with weights that reproduce
both totals. These weights have the form of the combined number and
mass weights that PartMC uses for its computational particles
\citep{DeVille2011, DeVille2019}.

Every component of the method is \dfn{equivariant under dilution}.
When its input is diluted or concentrated by a factor $a$, its output
is unchanged, except that the extensive quantities, among them the
particle weights, are multiplied by $a$. We build this property into
the method because it holds physically. Dilution changes the number
concentration of a population but not its particles, and in the
atmosphere entrainment, mixing and transport change number
concentrations by orders of magnitude.

We evaluate generative AeroMELD on held-out scenarios of a library of
particle-resolved box-model simulations, with the diagnostics of the
whole particle populations as the reference.
Section~\ref{sec:method} describes the method, and
Section~\ref{sec:data} the scenario library and the evaluation.
Sections~\ref{sec:results} and~\ref{sec:cond} present the generation
from particle populations and from partial observations, and
Section~\ref{sec:discussion} gives the discussion and our
conclusions.

\section{Method}
\label{sec:method}

\begin{figure*}
  \centering
  \includegraphics[width=\textwidth,height=0.7\textheight,keepaspectratio]{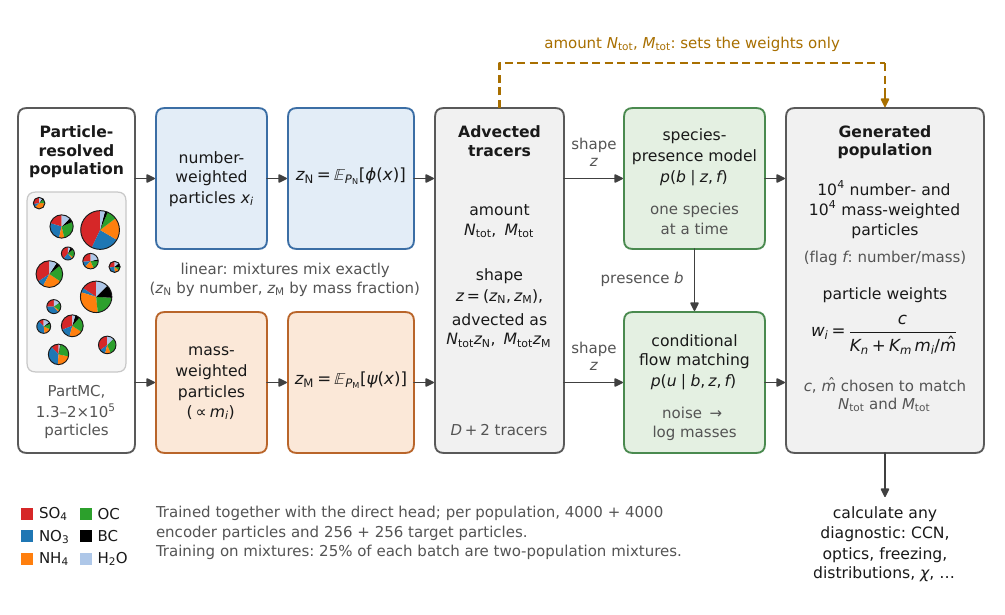}
  \caption{Schematic of the encoder and the particle generator. The
    encoder represents a particle-resolved population by the latent
    state $z=(\zN,\zM)$. Its two linear branches average learned
    particle features, one over number-weighted particles and the
    other over mass-weighted particles. The latent state describes the
    shape of the population, and a host model advects it together with
    the amount of the population, the total number concentration
    $\ntot$ and the total mass concentration $\Mtot$. The particle
    generator sees only $z$, so it is equivariant under dilution. A
    species-presence model predicts which species a particle contains,
    and a conditional flow-matching model generates the masses of the
    present species. The same particle generator generates
    number-weighted and mass-weighted particles, selected by a flag,
    and the particle weights combine them into one population with
    the advected $\ntot$ and $\Mtot$. Particles are drawn as pies of
    their species mass fractions.}
  \label{fig:schematic}
\end{figure*}

\subsection{Particle populations and equivariance under dilution}
\label{sec:populations}
\label{sec:equivariance}

We describe an aerosol population in the way that a particle-resolved
model such as PartMC stores it, as a set of $K$ weighted computational
particles $\pi=\{(n_i,x_i)\}_{i=1}^{K}$. Here $x_i\in\RR^A_{\ge 0}$
holds the masses of the $A=15$ species in particle $i$
(Section~\ref{sec:library}), and $n_i$ is the number concentration
that the computational particle represents. We write $m_i$ for the
total mass of particle $i$. The total number concentration, the total
mass concentration and the mean particle mass of the population are
\begin{equation}
  \ntot=\sum_i n_i, \qquad \Mtot=\sum_i n_i m_i, \qquad
  \Mbar=\Mtot/\ntot.
\end{equation}

Two probability distributions describe the particles of a population
independently of its amount. The \dfn{number-weighted particle
  distribution} $P_{\mathrm N}$ and the \dfn{mass-weighted particle
  distribution} $P_{\mathrm M}$ give particle $i$ the probabilities
\begin{equation}
  \label{eq:PNPM}
  P_{\mathrm N}(x_i)=\frac{n_i}{\ntot},\qquad
  P_{\mathrm M}(x_i)=\frac{n_i m_i}{\Mtot}
  =\frac{m_i}{\Mbar}\,P_{\mathrm N}(x_i).
\end{equation}
A \dfn{number-weighted sample} is a set of particles drawn
independently from $P_{\mathrm N}$, and a \dfn{mass-weighted sample}
is drawn from $P_{\mathrm M}$. The extensive diagnostics of this
paper, such as the size distributions and the optical coefficients,
are $\ntot$ times an average over $P_{\mathrm N}$. The intensive
diagnostics, namely the CCN activated fraction and the frozen
fraction, are averages over $P_{\mathrm N}$.

Diluting a population by a factor $a>0$ multiplies every $n_i$ by
$a$. It therefore multiplies $\ntot$, $\Mtot$ and every extensive
diagnostic by $a$, and it leaves $P_{\mathrm N}$, $P_{\mathrm M}$,
$\Mbar$ and every intensive diagnostic unchanged. For this reason, we
require every component of the method to be \dfn{equivariant under
  dilution}. When the input of a component is diluted by $a$, its output must be
unchanged, except that its extensive parts are multiplied by $a$. We
build this property into the architecture rather than learn it from
data. Every network receives only inputs that are invariant under
dilution, and $\ntot$ and $\Mtot$ enter only as multipliers of the
particle weights and of the extensive outputs.

\subsection{Latent state}
\label{sec:encoder}

The encoder of AeroMELD \citep{saleh2026aeromeld} computes the latent
state as the number-weighted average of learned particle features,
\begin{equation}
  \label{eq:zN}
  \zN=\EE_{P_{\mathrm N}}[\phi(x)]=\sum_i\frac{n_i}{\ntot}\,\phi(x_i).
\end{equation}
Here the \dfn{feature map} $\phi$ is a fully connected neural network
that assigns a vector of features to each particle. However, most of
the mass of a population is in a few large particles, which a
number-weighted sample rarely contains (\ref{app:bridge}).
We therefore add a \dfn{mass-weighted branch}, which averages a second
feature map $\psi$ over the mass-weighted distribution,
\begin{equation}
  \label{eq:zM}
  \zM=\EE_{P_{\mathrm M}}[\psi(x)]=\sum_i\frac{n_i m_i}{\Mtot}\,\psi(x_i).
\end{equation}
The latent state is $z=(\zN,\zM)$ (Figure~\ref{fig:schematic}). Its size is
$D=D_{\mathrm N}+D_{\mathrm M}$, and the two branches have equal size,
$D_{\mathrm N}=D_{\mathrm M}=D/2$. Both branches are averages over a
probability distribution of the particles, so they are invariant under
dilution.

Because both branches are ratios of quantities that are linear in the
particle weights, the latent state of a mixture follows exactly from
the latent states of its parts. When populations 1 and 2, with number
concentrations $N_1$ and $N_2$ and mass concentrations $M_1$ and
$M_2$, are scaled by nonnegative factors $\lambda_1$ and $\lambda_2$, for example their
volume fractions, and combined, the mixture has
\begin{equation}
  \label{eq:mixing}
  \begin{aligned}
    \ntot &= \lambda_1 N_1+\lambda_2 N_2,\\
    \Mtot &= \lambda_1 M_1+\lambda_2 M_2,\\
    \zN &= \frac{\lambda_1 N_1\,z_{\mathrm N,1}+\lambda_2 N_2\,z_{\mathrm N,2}}{\lambda_1 N_1+\lambda_2 N_2},\\
    \zM &= \frac{\lambda_1 M_1\,z_{\mathrm M,1}+\lambda_2 M_2\,z_{\mathrm M,2}}{\lambda_1 M_1+\lambda_2 M_2}.
  \end{aligned}
\end{equation}
The number-weighted branch therefore mixes with number fractions, and
the mass-weighted branch mixes with mass fractions. In the
concentrations $(\ntot,\Mtot,\ntot\zN,\Mtot\zM)$, mixing is addition,
and dilution multiplies all of them by $a$, as for any other aerosol
tracer. A host model can therefore advect a latent state of size $D$
as $D+2$ tracers and add emissions to it.

We estimate the two branches from a number-weighted sample of $K_n$
particles and a mass-weighted sample of $K_m$ particles, as
$\zN\approx K_n^{-1}\sum_i\phi(x_i)$ and
$\zM\approx K_m^{-1}\sum_i\psi(x_i)$, with $K_n=K_m=10^4$. The input
of each feature map is the standardized $\log_{10}$ species masses of
a particle together with its species-presence mask, which marks the
species with nonzero mass.

\subsection{Particle generator}
\label{sec:generator}
\label{sec:heads}

The particle generator describes the shape of the population, which is
the distribution of a single particle given $z$. A generated particle
must be able to contain some species and lack others, but a
continuous probability density cannot represent masses that are zero.
We therefore represent a particle by its \dfn{presence pattern}
$b\in\{0,1\}^A$, which records the species with nonzero mass, and by
the vector $u$ of the $\log_{10}$ masses of the present species. The
particle generator factorizes into a model for the presence pattern and
a model for the masses given the pattern
(Figure~\ref{fig:schematic}),
\begin{equation}
  \label{eq:generator}
  p(x\mid z,f)=p(b\mid z,f)\,p(u\mid b,z,f).
\end{equation}
The flag $f\in\{\mathrm N,\mathrm M\}$ selects number-weighted or
mass-weighted generation, so one particle generator generates both
kinds of particles. Its inputs $z$ and $f$ are invariant under
dilution.

The \dfn{species-presence model} is autoregressive. It predicts the
presence of the 15 species one at a time in a fixed order. A fully
connected neural network gives the probability that each species is
present from $(z,f)$ and the presence of the species before it. The
model therefore learns which particle types a population contains and
how often each occurs, which is the mixing state at the level of which
species occur together in a particle.

We generate the masses of the present species by conditional
\dfn{flow matching} \citep{lipman2023flow}. Flow matching learns a
velocity field $v_\theta$ that moves a point drawn from a standard
normal distribution to a particle when an ordinary differential
equation is integrated over a pseudo-time $t$ from 0 to 1. We use the
straight paths of rectified flow \citep{liu2023flow}. For a training
particle $u$, noise $\epsilon\sim\mathcal N(0,I)$ and a time
$t\sim U(0,1)$, the point $u_t=(1-t)\epsilon+tu$ on the path has the
velocity $u-\epsilon$, and the training loss is
\begin{equation}
  \mathcal L_{\mathrm{FM}}=
  \EE\,\bigl\|v_\theta(u_t,t,b,z,f)-(u-\epsilon)\bigr\|^2_b,
\end{equation}
where the norm is taken over the present species only. The velocity
field is a fully connected neural network of $(u_t,t,b,z,f)$ and a
learned vector that represents the presence pattern. To generate a
particle, we integrate $\mathrm du/\mathrm dt=v_\theta$ from noise at
$t=0$ to $t=1$ in 32 steps.

\subsection{Direct head and training}
\label{sec:mixup}

The \dfn{direct head} is a fully connected neural network that
predicts the diagnostics from $z$ without generating particles. It
predicts intensive quantities, which are multiplied by the amount of
the population. The number distribution is predicted as fractions in
the size bins, multiplied by $\ntot$. The speciated mass distribution
is predicted as fractions of the mass, and the scattering and
absorption coefficients per unit mass, and all three are multiplied by
$\Mtot$. The head also predicts the CCN activated fraction and the
logarithm of the frozen fraction.

We train the encoder, the particle generator and the direct head
together. The training loss is the negative log-likelihood of the
presence patterns plus the flow-matching loss, plus 10 times the error
of the direct head. This error is the error metric of
Section~\ref{sec:metrics}, relative to the diagnostics of the whole
populations.

Equation~(\ref{eq:mixing}) gives the latent state of a mixture, but it
does not ensure that the decoders reproduce the mixture from this
latent state. We therefore train on mixtures of populations
\citep[cf.\ mixup,][]{zhang2018mixup, curtis2026wrfaeromeld}. In each training batch, 25\% of
the populations are mixtures of two training populations, with a
volume fraction $\lambda\sim U(0,1)$ of the first. The diagnostics of
a mixture follow from those of its parts, because the extensive
diagnostics add and the intensive diagnostics are averages weighted
by the number fractions.

\subsection{Weights of the generated particles}
\label{sec:bridge}

The particle generator generates $K_n$ number-weighted particles, with
density $p_{\mathrm N}$, and $K_m$ mass-weighted particles, with
density $p_{\mathrm M}(x)=m(x)\,p_{\mathrm N}(x)/\Mbar$. This relation
is the continuous form of Eq.~(\ref{eq:PNPM}). Together, the two sets
of particles are a sample of
$(K_n p_{\mathrm N}+K_m p_{\mathrm M})/(K_n+K_m)$ rather than of
$p_{\mathrm N}$. We therefore give each particle an importance weight,
which is the number concentration that it represents, chosen to
correct for the way in which it was sampled. The balance-heuristic
weights of importance sampling
\citep{veach1995optimally, meng1996simulating, shirts2008statistically}
are
\begin{equation}
  \label{eq:bridge}
  w_i=\frac{\ntot\,p_{\mathrm N}(x_i)}{K_n p_{\mathrm N}(x_i)+K_m p_{\mathrm M}(x_i)}
  =\frac{\ntot}{K_n+K_m\,m_i/\Mbar}.
\end{equation}
With these weights the small particles are represented mainly by the
number-weighted sample, and the large particles by the mass-weighted
sample.

A host model advects both $\ntot$ and $\Mtot$, so we choose the
weights to reproduce both. We keep the form of Eq.~(\ref{eq:bridge}),
\begin{equation}
  \label{eq:bridgematch}
  w_i=\frac{c}{K_n+K_m\,m_i/\hat m},
\end{equation}
and choose $c$ and $\hat m$ so that $\sum_iw_i=\ntot$ and
$\sum_iw_im_i=\Mtot$. The weighted mean particle mass increases
monotonically with $\hat m$, from the harmonic mean of the generated
particle masses as $\hat m\to0$ to their arithmetic mean as
$\hat m\to\infty$. A solution therefore exists whenever $\Mbar$ lies
between these two means. Otherwise we set $\hat m$ to the nearer
limit. The weights are proportional to $\ntot$, and they depend on
$\Mtot$ only through $\Mbar$, so diluting the population multiplies
every weight by $a$ and changes nothing else.

These weights have the form of the weights of the computational
particles in PartMC. In PartMC, a particle of radius $r$ represents
the number concentration $\bigl(\sum_g n_g(r)^{-1}\bigr)^{-1}$, where
each \dfn{weight group} $g$ prescribes a power law $n_g(r)$
\citep{DeVille2011, DeVille2019}. The combined number and mass
weighting of PartMC uses a flat group and a group with
$n_g\propto r^{-3}$, and at constant particle density this combined
weight has the form of Eq.~(\ref{eq:bridgematch}). A generated
population is therefore a weighted particle population of the kind
that PartMC uses. Our weights are functions of the particle mass,
whereas those of PartMC are functions of the particle volume, so the
two must be reconciled where the particle density varies.

\subsection{Conditional generation from partial observations}
\label{sec:condmethod}

Where a simulation must be started from observations, the latent
state is not known. Only a few properties of the aerosol are observed,
and many populations with different amounts of black carbon and dust
and different mixing states are consistent with them. We therefore
generate an ensemble of populations, whose spread estimates the
uncertainty that is not constrained by the observations.
\citet{saleh2025reconstructingaerosolstatepartial} learned such
conditional distributions over binned aerosol states. We instead learn
the distribution of the latent state given the observations and
decode each sample.

As an example, we use the observations of
\citet{saleh2025reconstructingaerosolstatepartial}, which mimic a
common combination of instruments, an SMPS and an ACSM. These
\dfn{SMPS- and ACSM-like observations} $y$ have 11 components. The
SMPS-like components are the number concentrations in the 7
wet-diameter bins of the diagnostics between 10 and 562~nm. The
ACSM-like components are the bulk mass concentrations of sulfate,
nitrate, ammonium and total organics. We compute the observations from
the whole populations. They contain no information on black carbon,
dust, sea salt or coarse particles.

Diluting a population multiplies every component of $y$ by $a$, and so
also the observed number concentration
$N_{\mathrm{SMPS}}=\sum_{c=1}^{7}y_c$. The conditional model therefore
receives only the ratios $y_c/N_{\mathrm{SMPS}}$, which are invariant
(\ref{app:training}). It predicts the target
$T=(z,\log_{10}\Mbar,\log_{10}(\ntot/N_{\mathrm{SMPS}}))$, which is
also invariant. A generated member then has
$\ntot=N_{\mathrm{SMPS}}\cdot(\ntot/N_{\mathrm{SMPS}})$ and
$\Mtot=\ntot\Mbar$, so the ensemble for diluted observations is the
same ensemble, diluted.

We keep the encoder and the decoders fixed and learn the distribution
$p(T\mid y)$ with a second conditional flow-matching model. Its
velocity field acts in the space of $T$ and is conditioned on the
ratios $y_c/N_{\mathrm{SMPS}}$. It is a fully connected neural
network, trained on the training populations (\ref{app:training}).
Each sample of $T$ is one ensemble member. The particle generator
decodes it into $K_n+K_m$ particles with the weights of
Eq.~(\ref{eq:bridgematch}), and the direct head decodes it into
diagnostics. Because the observations are linear in the
particle weights, the particles of a member can also be reweighted so
that they match the observations to within a set tolerance
(\ref{app:tilt}).

\section{Data and evaluation}
\label{sec:data}

\subsection{Scenario library and particle samples}
\label{sec:library}

We train and evaluate generative AeroMELD on the PartMC-MOSAIC
scenario library of \citet{saleh2026aeromeld}. The library consists of
1000 box-model scenarios that start from the same initial aerosol and
differ in their emissions and meteorology, so their populations
differ increasingly with time. Each scenario is output hourly for
25 hours, which gives 25{,}000 particle populations. Each population
is restricted to PM$_{10}$, that is, to particles with a wet diameter
below 10~\si{\micro\meter}, and contains about $1.3$--$2\times10^5$
computational particles. Each particle is composed of up to 15
species: sulfate, nitrate, chloride, ammonium, sodium, black carbon,
primary organic carbon, marine organic carbon, other inorganic
material, which represents mineral dust, aerosol water, and five lumped
secondary organic species from aromatic precursors (two species),
alkanes, olefins and $\alpha$-pinene.

We divide the 1000 scenarios at random into 800 training scenarios,
or 20{,}000 populations, and 200 test scenarios, or 5000 populations.
Each test scenario is therefore held out with all 25 of its output
times, and every result in this paper is for the test populations.
\ref{app:training} gives the sizes of the networks and their training
settings.

For each population we draw a number-weighted sample and a
mass-weighted sample of $10^4$ particles each, and we store the exact
mean particle mass $\Mbar$. In every evaluation, the \dfn{truth} is
the set of diagnostics of the \emph{whole} population, computed over
all of its particles, so the reference has no sampling error. We
report results over all test populations.

\subsection{Diagnostics and error metric}
\label{sec:metrics}

We use the diagnostics of \citet{saleh2026aeromeld}. The size-resolved
diagnostics are the number, mass and speciated mass distributions in
15 logarithmically spaced wet-diameter bins between 1.8~nm and
10~\si{\micro\meter}. The bulk diagnostics are the masses of the
species. The CCN spectra are computed from $\kappa$-K\"ohler theory
\citep{petters2007single} at $T=287$~K. The scattering and absorption
coefficients are computed from Mie theory at wavelengths of
300--1000~nm, with particles that contain black carbon or dust treated
as core--shell particles. The immersion-freezing spectra are the
frozen fraction from $-40$ to $0~^\circ$C, computed from an
ice-nucleation-active-site parameterization for dust and black carbon.
We also compute the mixing-state index $\chi$
\citep{riemer2013mixing} from the dry species of the weighted
particles.

Following \citet{saleh2026aeromeld}, we measure the error of a
predicted diagnostic vector $\hat y$, compared with the truth $y$, by
the symmetric relative error
\begin{equation}
  \label{eq:symrel}
  e(\hat y,y)=\frac{\|\hat y-y\|_2}{\|\hat y\|_2+\|y\|_2}.
\end{equation}
We apply it to the CCN activated fraction at supersaturations of
0.1--0.6\%, to the logarithms of the scattering and absorption
coefficients, with a floor of 0.1~Mm$^{-1}$, to the logarithm of the
frozen fraction between $-25$ and $-10~^\circ$C, and to the number,
total-mass, speciated-mass ($15\times15$) and bulk-species-mass
distributions. We report the mean of $e$ over the test populations,
in percent. The direct head is trained with this metric on these
ranges and bins, whereas the particle generator never sees them. As a
reference that uses no latent state, the \dfn{one-tracer baseline}
assigns to every population the training mean of each intensive
diagnostic and of each extensive diagnostic per particle, multiplied
by $\ntot$.

\subsection{Evaluation of conditional generation}
\label{sec:condeval}

We evaluate conditional generation on the test populations. The
observations $y$ of a test population are the only input, and its
diagnostics are the truth. From $y$, the conditional model produces
an \dfn{ensemble} of $K$ \dfn{members}. For the particle generator,
each member is a generated population of $10^3+10^3$ number- and
mass-weighted particles. For the direct head, each member is the set
of diagnostics decoded from one latent sample.

The \dfn{ensemble-mean error} is Eq.~(\ref{eq:symrel}) applied to the
mean of the diagnostics of the members. It is the error of one
estimate per test population, and it is smaller than the mean error of
the individual members, which also contains the spread of the
ensemble. We compute it for ensembles of $K=8$ generated populations
and $K=32$ members of the direct head, and we average it over 1000
test populations, drawn at random.

We evaluate the \dfn{calibration} of the ensembles with 100-member
ensembles for 200 test populations and seven scalar diagnostics. These
are the number and total mass concentrations, the black-carbon and
dust masses, the CCN activated fraction at about 0.25\%
supersaturation, the absorption coefficient at 600~nm, and the frozen
fraction at about $-17~^\circ$C. For each diagnostic we report the
percentage of test populations whose true value lies outside the
5--95\% range of the ensemble, which is 10\% for a calibrated
ensemble.

\section{Generation from particle populations}
\label{sec:results}

In this section, generative AeroMELD has a latent state of size
$D=32$, which a host model advects as 34 tracers. The encoder computes
the latent state of each test population from $10^4+10^4$ number- and
mass-weighted particles, and the particle generator decodes it into
$10^4+10^4$ weighted particles. We compare the diagnostics of these
particles and those of the direct head with the diagnostics of the
whole population.

\subsection{An example population}
\label{sec:mixstate}

\begin{figure*}
  \centering
  \includegraphics[width=\textwidth]{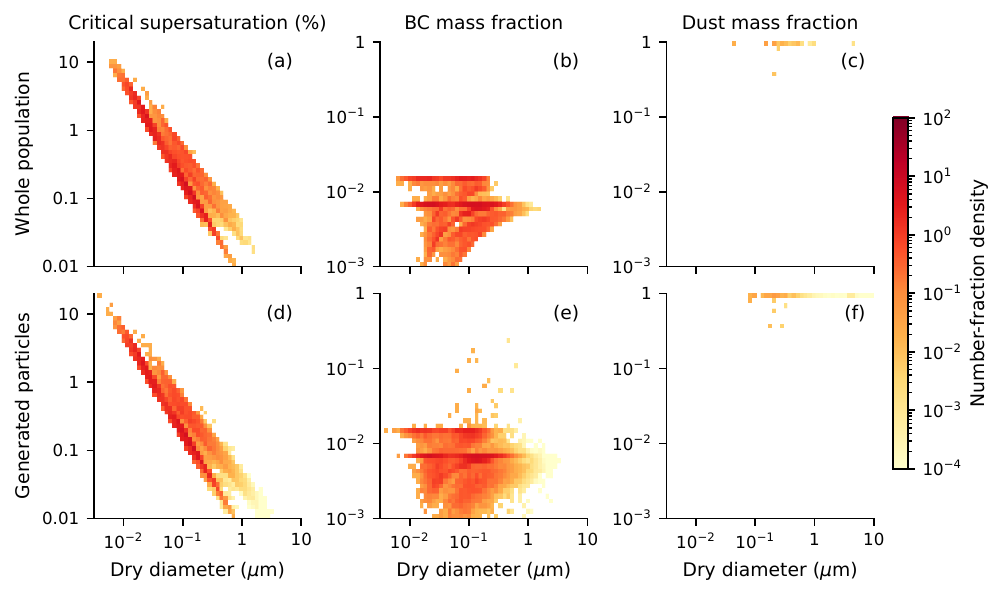}
  \caption{Mixing state of test population 15349. The panels show the
    number-fraction density of the particles as a function of dry
    diameter and of (a, d) the critical supersaturation, (b, e) the
    black-carbon dry mass fraction and (c, f) the dust dry mass
    fraction. The top row is an exact sample of the whole population,
    with $10^4$ number-weighted and $10^4$ mass-weighted particles, and
    the bottom row is the $10^4+10^4$ particles generated with $D=32$
    (34 tracers). Panels
    (b), (c), (e) and (f) show only the particles in which the mass
    fraction of the species is at least $10^{-3}$.}
  \label{fig:mixmaps}
\end{figure*}

\begin{figure*}
  \centering
  \includegraphics[width=\textwidth]{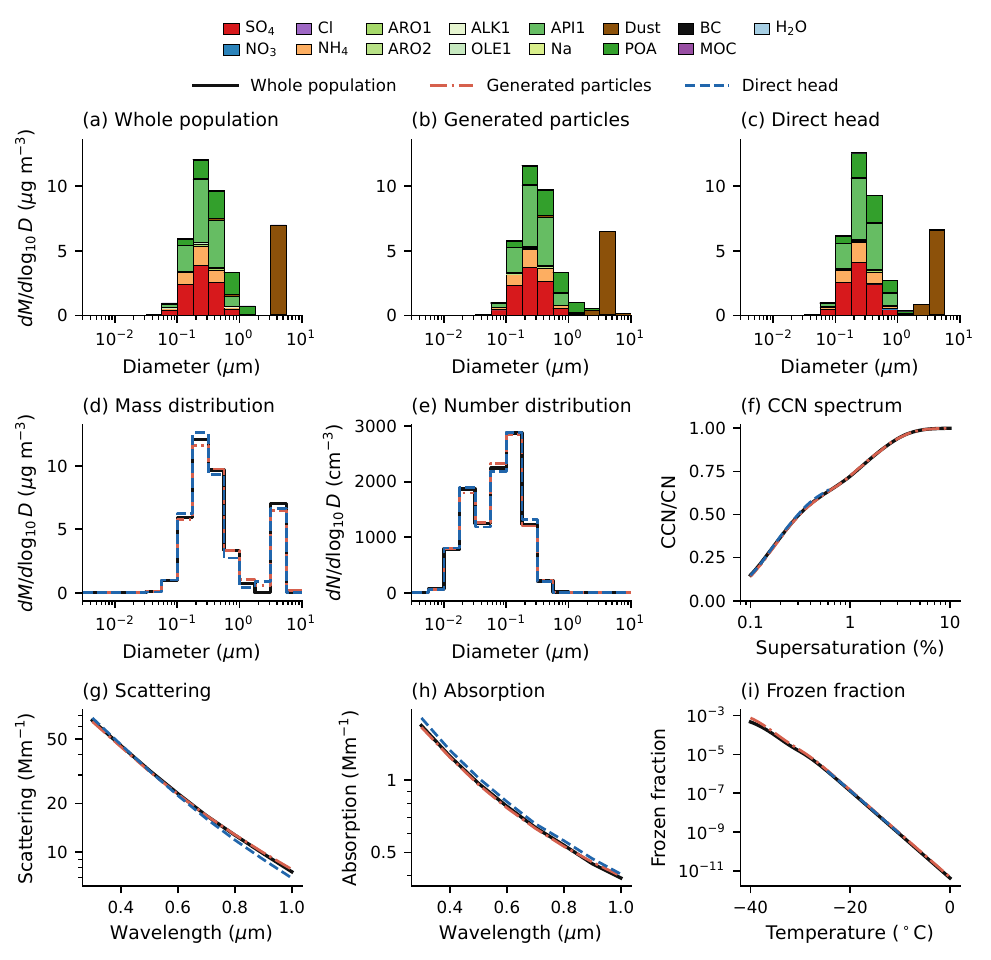}
  \caption{Diagnostics of test population 15349 from generative
    AeroMELD with $D=32$ (34 tracers). (a)--(c) Speciated mass
    distribution of the whole population, of the $10^4+10^4$ generated
    particles and of the direct head. (d)--(i) Mass and
    number distributions, CCN spectrum, scattering and absorption
    spectra, and frozen-fraction spectrum of the whole population
    (black), the generated particles (red) and the direct head (blue).
    The direct head predicts the CCN spectrum only for
    supersaturations of 0.1--0.6\% and the frozen fraction only between
    $-25$ and $-10~^\circ$C.}
  \label{fig:example}
\end{figure*}

The generated particles reproduce the mixing state of a typical test
population at the level of individual particles
(Figure~\ref{fig:mixmaps}). We show population 15349 because it
combines fine sulfate and organic particles, coated black carbon and a
separate dust mode, and because the errors of its generated particles
are fairly representative. Seven of the eight errors are below the
median of the test populations and one above (19th to 59th
percentile). Its dust mode, at
3--6~\si{\micro\meter}, holds 18\% of its mass, and its critical
supersaturation has two branches, which correspond to fresh and aged
particles. The particles that contain black carbon form two bands of
coating, and the dust particles form a separate population. The
generated particles reproduce each of these features. Their
mixing-state index $\chi$ is 0.315, compared with 0.322 for the whole
population. The particle generator broadens the sharp lines in
composition that the populations of the library contain, and it
generates a few coarse particles with sizes between those of the fine
particles and the dust mode.

The diagnostics of the generated particles and of the direct head
agree with those of the whole population (Figure~\ref{fig:example}).
Both decoders reproduce the coarse dust mode. For the generated particles, the errors for CCN,
scattering and absorption are 0.3--1.3\%, and the speciated-mass
error is 3.8\%, compared with 6.3\% for the direct head.

\subsection{Accuracy over the test set}
\label{sec:accuracy}

\begin{table*}
  \centering
  \small
  \begin{tabular}{lrrrrrrrr}
    \toprule
    & CCN & Scat. & Abs. & Frozen & \makecell[r]{Spec.\\mass} & Number & \makecell[r]{Mass\\dist.} & \makecell[r]{Bulk\\mass} \\
    \midrule
    Generated particles & 1.33 & 0.67 & 3.98 & 0.72 & 7.31 & 2.76 & 5.98 & 1.84 \\
    Direct head & 1.23 & 0.83 & 4.86 & 0.98 & 6.93 & 3.26 & 5.27 & 2.66 \\
    \midrule
    Exact sample, $10^4+10^4$ & 0.40 & 0.12 & 0.56 & 0.05 & 0.79 & 0.88 & 0.72 & 0.29 \\
    One-tracer baseline & 5.76 & 15.7 & 52.7 & 9.60 & 66.9 & 17.2 & 58.4 & 62.4 \\
    \bottomrule
  \end{tabular}
  \caption{Mean error (\%) over the test populations, relative to the
    diagnostics of the whole populations. Generative AeroMELD has
    $D=32$ (34 tracers), and the diagnostics of the generated particles
    are computed from $10^4+10^4$ particles. The exact sample consists
    of $10^4$ number-weighted and $10^4$ mass-weighted particles of the
    whole population, with the weights of \ref{app:bridge}.}
  \label{tab:accuracy}
\end{table*}

\begin{figure}
  \centering
  \includegraphics[width=\columnwidth]{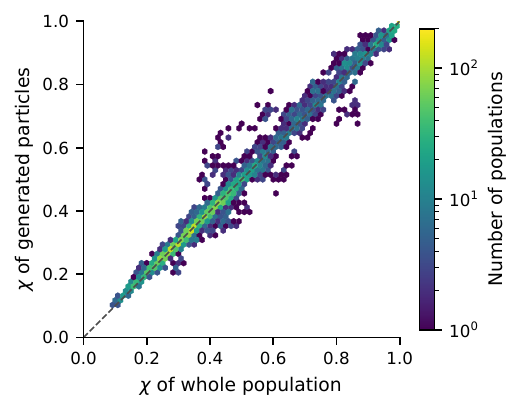}
  \caption{Mixing-state index $\chi$ of the particles generated with
    $D=32$ (34 tracers) as a function of $\chi$ of the whole
    population, for the test populations.}
  \label{fig:chi}
\end{figure}

Over the test populations, the generated particles are as accurate as
the direct head (Table~\ref{tab:accuracy}). Neither decoder is
consistently better. The particles have the lower error for
absorption, 4.0\% compared with 4.9\%, and the head for speciated
mass, 6.9\% compared with 7.3\%, and their errors differ by less than
a factor of 1.5 for every diagnostic. Both decoders remove
most of the error of the one-tracer baseline. Exact samples of
$10^4+10^4$ particles are 3--14 times more accurate than the generated
particles, so most of their error comes from the model, not from the
finite number of particles.
When the model is retrained with two other random divisions of the
scenarios into training and test sets, the errors of the generated
particles change by at most 35\% and those of the direct head by at
most 24\%, and the two decoders remain similarly accurate.
On a GPU, generating $10^4+10^4$ particles and computing their
diagnostics takes about 0.4~s per population, which is about $10^6$
times the cost of the direct head for a batch of latent states.

The generated particles reproduce the mixing-state index with little
bias (Figure~\ref{fig:chi}). Over the test populations, the mean
absolute error of $\chi$ is 0.015, its bias is 0.002, and the
error exceeds 0.1 for 1.9\% of the populations. Neither decoder was
trained on $\chi$. \ref{app:choices} compares the generated particles with exact
samples and tests the decoding of mixtures.

\subsection{Accuracy and the number of tracers}
\label{sec:sweep}

\begin{figure*}
  \centering
  \includegraphics[width=\textwidth]{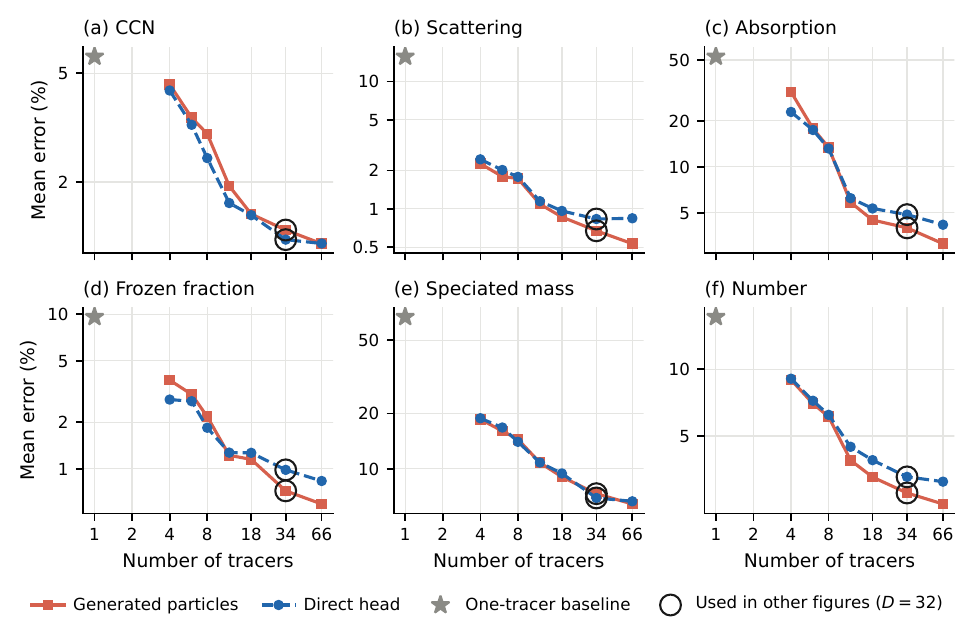}
  \caption{Mean error over the test populations as a function of the
    number of tracers, $D+2$, for six diagnostics. The lines show the
    diagnostics of $10^4+10^4$ generated particles (red) and of the
    direct head (blue), each for models trained with that number of
    tracers. The star shows the one-tracer baseline. The
    circles mark the 34 tracers ($D=32$) that are used in all other
    figures and tables of the main text.}
  \label{fig:sweep}
\end{figure*}

The number of tracers sets the cost of transport in a host model, so
we train generative AeroMELD with latent sizes $D=2$--64
(Figure~\ref{fig:sweep}). The errors of both decoders decrease most
when the number of tracers is small. With 12 tracers ($D=10$), the
errors of the generated particles in these six diagnostics are
1.4--1.7 times those with 34 tracers, and those of the direct head
1.3--1.6 times. From 34 to 66 tracers, the errors of the generated
particles decrease by a further 11--21\%, and those of the direct
head by at most 15\%. We chose 34 tracers for the main results as a
compromise between the cost of transport and the accuracy. The two decoders have similar errors for every
number of tracers. In these six diagnostics they differ by less than
a factor of 1.6. The error in $\chi$ follows
the same pattern. It is 0.10 with 4 tracers, 0.040 with 12, 0.028 with
18, 0.015 with 34 and 0.013 with 66. \ref{app:latentsize} shows the
example population for $D=16$, 32 and 64.

\section{Generation from partial observations}
\label{sec:cond}

In this section we generate populations from the SMPS- and ACSM-like
observations alone, with the method of
Section~\ref{sec:condmethod}. The conditional model draws latent
states of generative AeroMELD with $D=32$, and the particle generator
decodes each of them into one member of $10^3+10^3$ particles. We
evaluate the ensembles as described in Section~\ref{sec:condeval}. For
comparison, we decode the same latent states with the direct head.
The results also show which properties of a population these
observations determine and which they leave open.

\subsection{Example ensemble}
\label{sec:condexamples}

\begin{figure*}
  \centering
  \includegraphics[width=\textwidth]{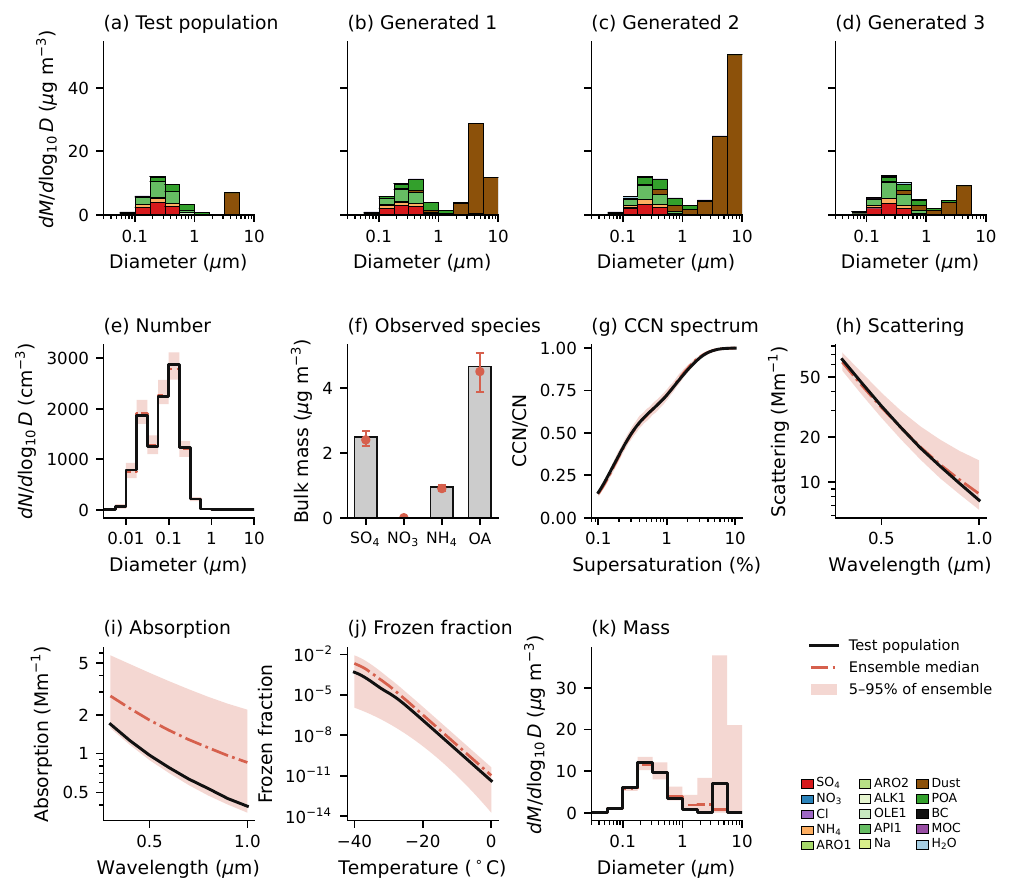}
  \caption{Generation from the SMPS- and ACSM-like observations of
    test population 15349. (a) Speciated mass distribution of the
    test population. (b)--(d) Three of the 100 populations generated
    from its observations alone, with $D=32$ (34 tracers). (e)--(k) Number distribution, bulk
    masses of the observed species, CCN spectrum, scattering and
    absorption spectra, frozen-fraction spectrum and mass distribution
    of the 100 generated populations, as the median (red) and the
    5--95\% range (shading), compared with the test population
    (black). In (f), the bars show the test population.}
  \label{fig:condex}
\end{figure*}

We compute the observations of test population 15349, the same
example as Section~\ref{sec:mixstate}, generate 100 populations using only
these observations, and compare their diagnostics with those of the test population
(Figure~\ref{fig:condex}). This population consists of fine
sulfate and organic particles and of coarse dust, which the
observations do not include. The generated populations have similar
fine modes, so they reproduce the number distribution, the bulk
masses of the observed species and the CCN spectrum closely, and the
scattering at short wavelengths. However, the members disagree on the amount of coarse dust.
Their dust mass has a median of 1.7, compared with
1.8~\si{\micro\gram\per\cubic\meter} in the test population, and a
5--95\% range from nearly zero to 16~\si{\micro\gram\per\cubic\meter}. This
uncertainty propagates to the diagnostics that depend on the coarse
particles and on black carbon. The frozen fraction at
$-17$~\si{\celsius} spans nearly three decades, and the median
absorption is 1.7--2.2 times that of the test population, because
the median black-carbon mass of the members is 1.9 times that of the
test population.

\subsection{Accuracy}
\label{sec:condparticles}

\begin{table*}
  \centering
  \small
  \begin{tabular}{lrrrrrr}
    \toprule
    & CCN & Scat. & Abs. & Frozen & \makecell[r]{Spec.\\mass} & Number \\
    \midrule
    Generated particles & 1.99 & 2.68 & 33.3 & 6.49 & 34.7 & 3.13 \\
    Direct head & 1.63 & 2.67 & 34.1 & 6.85 & 34.6 & 2.78 \\
    \midrule
    Particles from the true latent state & 1.88 & 0.78 & 3.96 & 0.65 & 7.88 & 3.92 \\
    Direct head on the true latent state & 1.31 & 0.90 & 5.08 & 0.95 & 7.26 & 3.32 \\
    One-tracer baseline & 5.68 & 15.8 & 51.9 & 9.67 & 66.8 & 16.8 \\
    \bottomrule
  \end{tabular}
  \caption{Ensemble-mean error (\%) of generation from the SMPS- and
    ACSM-like observations, for 1000 test populations. The particle
    ensembles have 8 members of $10^3+10^3$ particles, and the
    ensembles of the direct head have 32 members. All latent states
    have $D=32$ (34 tracers). The lower rows are
    references that use the latent state of the test population, with
    one population of $10^3+10^3$ particles, or only its number
    concentration.}
  \label{tab:cond}
\end{table*}

Populations generated from the observations reproduce the quantities
that the observations constrain (Table~\ref{tab:cond}). Their
ensemble-mean errors are 2.0\% for CCN and 3.1\% for number, compared
with 1.9\% and 3.9\% for a population generated from the true latent
state, so these errors change little when the latent state is not
known. The scattering error is 2.7\%, which is 3.4 times that from the
true latent state, because the coarse dust also scatters. The errors
for absorption, the frozen fraction and speciated mass are 33\%,
6.5\% and 35\%, which is 4.4 to 10 times those from the true latent
state. Reweighting the particles to match
the observations lowers the number and CCN errors further but raises
the speciated-mass error (\ref{app:tilt}).

The direct head has similar errors when it decodes the same latent
states. A regression from the observations directly to the
diagnostics, which uses no latent state, is at least as accurate for
the mean of these diagnostics (\ref{app:choices}). The advantage of
the generated ensembles is that each member is a particle population,
and that their spread indicates the uncertainty that is not
constrained by the observations.

\subsection{Quantities that the observations do not constrain}
\label{sec:condunobs}

\begin{figure*}
  \centering
  \includegraphics[width=\textwidth]{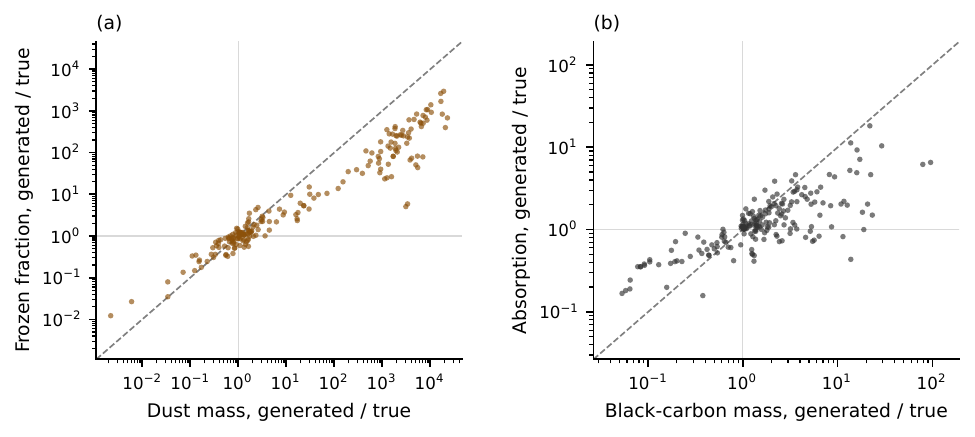}
  \caption{Errors of the generated ensembles in the quantities that
    the observations do not constrain, for 200 test populations with
    100-member ensembles ($D=32$, 34 tracers). Each point is one test
    population. (a) Ratio
    of the ensemble-mean frozen fraction at about $-17~^\circ$C to its
    true value, as a function of the same ratio for the dust mass.
    (b) Ratio of the ensemble-mean absorption coefficient at 600~nm to
    its true value, as a function of the same ratio for the
    black-carbon mass. Dashed lines mark equal ratios.}
  \label{fig:condunobs}
\end{figure*}

The observations constrain the fine and accumulation-mode particles,
which contain 99\% of the particles of a median test population.
However, they do not include dust, black carbon or sea salt, which
make up 41\% of the dry mass of a median test population, or the
particles above 562~nm, which hold 57\% of the dry mass. The errors of
the generated ensembles in the frozen fraction and in absorption
follow from their errors in the dust and black-carbon masses
(Figure~\ref{fig:condunobs}). Over the 200 test populations, the
ratio of the ensemble-mean frozen fraction to its true value follows
the same ratio for the dust mass over six decades, with a correlation
of 0.97 between their logarithms. The ratio for absorption follows
that for the black-carbon mass, with a correlation of 0.78, and the
errors in the black-carbon and dust masses together explain 75\% of
the variance of the error in absorption. For half of the test
populations, the ensemble-mean black-carbon mass is within a factor
of 2.2 of its true value, and the absorption within a factor of 1.6.

The observations identify dust-rich populations, but they cannot show
that dust is absent, because many training populations with similar
observations contain coarse dust. For the test populations with less than 1\% of
their dry mass as dust, 68\% of the members contain more than ten
times the true dust mass. Because immersion freezing is controlled by
the few largest dust particles, the ensemble-mean frozen fraction of
these populations is too high by about two orders of magnitude.
\citet{saleh2025reconstructingaerosolstatepartial} found the same
behavior with the same observations and attributed it to their
limited information.

\subsection{Calibration and observation noise}
\label{sec:condcoverage}
\label{sec:noise}

\begin{figure*}
  \centering
  \includegraphics[width=\textwidth]{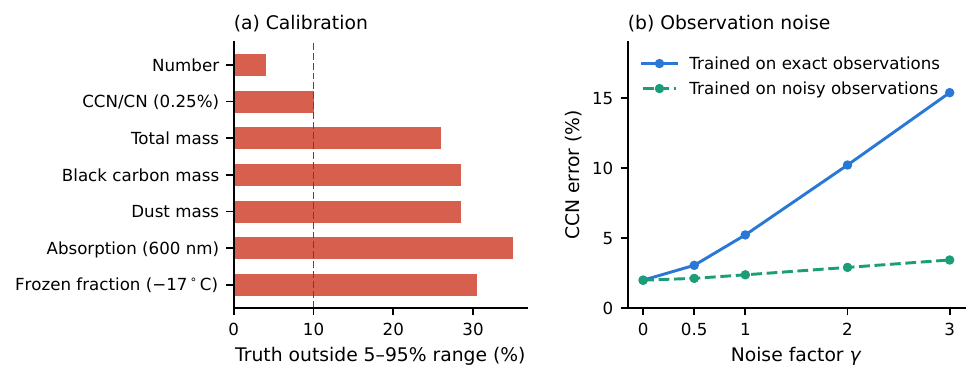}
  \caption{(a) Calibration of the 100-member ensembles ($D=32$, 34
    tracers) for 200 test populations. The bars show the percentage of test populations
    whose true value lies outside the 5--95\% range of the ensemble,
    for seven scalar diagnostics. The dashed line marks the 10\% of a
    calibrated ensemble. (b) CCN error of the generated ensembles as a
    function of the factor $\gamma$ that scales the instrument-like noise
    on the observations ($\gamma=1$ for typical instruments), for a
    conditional model trained on exact observations and for
    conditional models trained on observations with the same noise.}
  \label{fig:condnoise}
\end{figure*}

The spread of the ensembles indicates the uncertainty in the
unobserved quantities, but it underestimates this uncertainty
(Figure~\ref{fig:condnoise}a). The true number concentration and CCN
activated fraction lie outside the 5--95\% range of the ensemble for
4.0\% and 10\% of the test populations, compared with 10\% for a
calibrated ensemble, so the ensembles are not too narrow for these
observed quantities. In contrast, the true total mass, black-carbon mass, dust
mass, absorption and frozen fraction lie outside this range for
26--35\% of the test populations. The ensembles of the direct head
are narrower still: averaged over the
seven diagnostics, the truth lies outside their range for
30\% of the test populations, compared with 23\% for the generated
populations.

This is a limitation of the training data. The 25 populations of a
scenario are consecutive hours of one simulation, so the 800 training
scenarios contain few independent populations with similar
observations. The conditional model therefore fits its training
scenarios more closely than held-out scenarios, and its ensembles are
too narrow for new scenarios. More scenarios should improve the
calibration.

Real observations contain errors. We therefore add instrument-like
noise to the observations of the test populations, scaled by a factor
$\gamma$ (\ref{app:training}). For $\gamma=1$, which represents typical
instruments, the median relative error is 9\% for the SMPS-like bins
and 16\% for the ACSM-like masses. The conditional model that was
trained on exact observations is sensitive to this noise
(Figure~\ref{fig:condnoise}b). For $\gamma=1$, its CCN error increases
from 2.0\% to 5.2\% and its number error from 3.1\% to 8.8\%, and
for $\gamma=3$ its CCN error is 15\%. A conditional model that is trained
on observations with the same noise is much less sensitive. Its CCN
error is 2.4\% for $\gamma=1$ and 3.4\% for $\gamma=3$, and its
number error for $\gamma=1$ is 5.8\%. The noise also increases the errors of the
unobserved quantities. For $\gamma=1$, the speciated-mass error of the
model trained on noisy observations is 44\%, compared with 35\%
without noise. The conditional model should therefore be trained with
the noise of the instruments that provide the observations.

\section{Discussion and conclusions}
\label{sec:discussion}
\label{sec:conclusions}

In this paper we presented generative AeroMELD, which generates
weighted particle populations from compact information about an
aerosol, either tracers that a host model advects or partial
observations. The method represents a population by a latent state,
which consists of a small number of learned variables. The latent
state can be obtained in two ways. When a particle population is
available, an encoder computes its latent state, and a host model can
then advect it as tracers. When only partial observations are
available, a conditional model generates an ensemble of latent states
that are consistent with the observations. The latent state can also
be decoded in two ways. The first decoder, the particle generator,
generates a population of particles from it. The second decoder, the
direct head, predicts a fixed set of diagnostics from it without
generating particles.

We evaluated the method on held-out scenarios of a library of
particle-resolved simulations, with the diagnostics of the whole
populations as the reference. With 34 tracers, the generated
particles reproduce the diagnostics of
the test populations as accurately as the direct head, with errors of
about 1\% for CCN activity and scattering and 4--7\% for absorption
and the size-resolved composition. They also reproduce the mixing
state of the populations, including the mixing-state index, which was
not used in training. This accuracy requires mass-weighted particles
in the encoder and in the particle generator, because most of the
mass of a population is in a few large particles that number-weighted
samples rarely contain. The errors of both decoders decrease as
tracers are added, most rapidly up to about 18 tracers, so the number
of tracers can be chosen to balance the cost of transport against the
accuracy.

Because both decoders share one latent state, an application can
choose the decoder for each task without changing the tracers. When
only the diagnostics that the direct head predicts are needed in
every grid cell and time step, the direct head is the better choice,
because it is about $10^6$ times less expensive. The particle
generator is needed when the application needs a population, or
diagnostics that were not chosen in advance, such as the mixing-state
index here. A new parameterization, for example of ice nucleation,
can then be applied to stored latent states without retraining.

From SMPS- and ACSM-like observations, the generated ensembles
reconstruct the quantities that these observations constrain, such as
the number distribution and CCN activity, about as accurately as when
the population itself is known. Absorption, the frozen fraction and the amount
of dust remain uncertain for every method, because the observations
contain no information on black carbon, dust or coarse particles. For
one test population, the populations generated from its observations
have similar CCN spectra, but their frozen fractions at
$-17$~\si{\celsius} span nearly three orders of magnitude. For a
closure study, this means that agreement with a measured CCN spectrum
says little about the absorption or the ice-nucleating ability of the
population. The ensembles show this uncertainty but underestimate it,
which we attribute to the few independent scenarios of the training
library. Other instruments, such as an optical particle counter for
the coarse particles or a single-particle soot photometer for black
carbon, would constrain more of the population, and their
observations can be added to the conditional model without changes to
the method. When the observations contain noise, the conditional
model must be trained with the same noise.

This study has several limitations. First, the scenario library is
idealized. All scenarios start from the same initial aerosol, and
each source emits particles of a single composition, so the
populations contain sharp lines in composition space, which the
particle generator broadens. Second, the library samples a large
space of emissions and meteorology with only 1000 scenarios, so rare
combinations of sources are represented by only a few training
populations. Third, the observations are computed from the particles,
without a model of how the instruments measure them, which the use
with field measurements requires. Finally, the decoders are
nonlinear, so the decoded latent state of a mixture only approximates
the mixture of the decoded populations. An affine decoder of the
diagnostics would mix exactly, but \citet{curtis2026wrfaeromeld}
found it less accurate than a nonlinear decoder trained on mixtures.

The generated populations can serve as initial and boundary
conditions of particle-resolved models such as PartMC, in place of
lognormal modes with assumed compositions, for example when a
particle-resolved model is nested in a model that advects the latent
state. Their weights have the form of the combined number and mass
weights of PartMC, and their mixing state is learned from
particle-resolved simulations. They could also have other uses. For
measurements, the ensembles show which populations are consistent
with the measurements of a closure study, and they could be used to
test how much an additional instrument would constrain a property.
The same approach could apply to other particle populations, for
example to cloud droplets when a particle-based cloud model
\citep{Shima2009} is started from bulk quantities. All of these uses
require training on broader data, such as populations from
three-dimensional models with embedded particle-resolved aerosol.

\acknowledgments
This work was supported by the U.S. Department of Energy, Office of
Science, Office of Biological and Environmental Research, through
Phase~I of the Genesis Mission, under Sandia National Laboratories
grant number 2853743. This research used resources of the National Energy Research
Scientific Computing Center (NERSC), a Department of Energy User
Facility (project gen0019-2026).

During this work, the authors used Claude
(Anthropic) to write and run the analysis and model code, to carry
out the experiments under the authors' direction, and to draft the
manuscript text. The authors reviewed all code, results and text and
take full responsibility for the content of this paper.

The authors declare no conflicts of interest relevant to this study.

\datastatement
The particle-resolved scenario library can be accessed at
\url{https://doi.org/10.13012/B2IDB-2774261_V1}. The code of
generative AeroMELD, with the pipeline that produced every result in
this paper from the scenario library alone, is available at
\url{https://github.com/compdyn/generative-aeromeld}, and the version
used here (1.0.0) is archived at
\url{https://doi.org/10.5281/zenodo.24915323}.

\clearpage
\appsec{A}{Weights of pooled number- and mass-weighted particles}{app:bridge}

Let $p_{\mathrm N}$ be the number-weighted particle density of a
population, and let $p_{\mathrm M}(x)=m(x)p_{\mathrm N}(x)/\Mbar$ be
the mass-weighted density, where $\Mbar=\EE_{p_{\mathrm N}}[m]$ is the
mean particle mass. When $K_n$ draws from $p_{\mathrm N}$ and $K_m$
draws from $p_{\mathrm M}$ are pooled, they form a sample from
$q=(K_np_{\mathrm N}+K_mp_{\mathrm M})/(K_n+K_m)$. For any per-particle
function $f$, the extensive diagnostic $\ntot\EE_{p_{\mathrm N}}[f]$ is
then estimated without bias by $\sum_i w_if(x_i)$, with
\begin{equation}
  w_i=\frac{\ntot\,p_{\mathrm N}(x_i)}{(K_n+K_m)\,q(x_i)}
  =\frac{\ntot}{K_n+K_m m_i/\Mbar}.
\end{equation}
When $\Mtot$ is not known, $\Mbar$ can be estimated from the pooled
particles as the root of
$\Mbar=\sum_i m_i/(K_n+K_m m_i/\Mbar)$, at which the weights also sum
to $\ntot$.

The mass-weighted particles are needed because most of the mass of a
population is in a few large particles. For exact samples of the test
populations, the speciated-mass error of a number-weighted sample
decreases only from 45\% for $10^3$ particles to 30\% for
$2\times10^4$ particles, whereas $10^4$ number-weighted and $10^4$
mass-weighted particles with the weights above have an error of
0.8\% (Table~\ref{tab:accuracy}). Advecting $\Mtot$ together with $\ntot$ also improves the
generated populations. With the weights that match both totals
(Eq.~\ref{eq:bridgematch}), the bulk-mass error is 1.8\% and the
absorption error 4.0\%, compared with 4.9\% and 5.5\% when the mean
particle mass is estimated from the generated particles.

\appsec{B}{Soft tilting toward the observations}{app:tilt}

The observations of Section~\ref{sec:condmethod} are linear in the
particle weights, $y_c=\sum_i w_i h_c(x_i)$, where $h_c$ is a bin
indicator or a species mass. The particles of an ensemble member can
therefore be reweighted so that they reproduce the observations to
within a tolerance $\sigma$. Let $W^0=\sum_iw^0_i$ be the number
concentration of the member and $p^0_i=w^0_i/W^0$ its normalized
weights. \dfn{Soft tilting} replaces the weights by $w=W^0p$, where
$p$ minimizes
\begin{equation}
  \label{eq:soft}
  \KL(p\,\|\,p^0)+\frac{1}{2\sigma^2}\sum_c
  \Bigl(\sum_i p_i\tilde h_c(x_i)-\tilde y_c\Bigr)^2.
\end{equation}
Here $\KL$ is the generalized Kullback--Leibler divergence, and
$\tilde y_c=y_c/s_c$ and $\tilde h_c=W^0h_c/s_c$ are scaled by
$s_c=\max(y_c,\delta_cN_{\mathrm{SMPS}})$, with the offset $\delta_c$
of \ref{app:training}. In these variables soft tilting is equivariant
under dilution. The minimizer is an exponential tilt,
$p_i=p_i^0\exp(\eta\cdot\tilde h(x_i))$, whose multipliers $\eta$
maximize a strictly concave dual function with one unknown for each
observation, which we solve by Newton's method. In the limit
$\sigma\to0$, soft tilting becomes the calibration weighting of survey
sampling \citep{deville1992calibration}.

With $\sigma=0.3$, soft tilting reduces the error of the observations
recomputed from the particles from 8.3\% to 0.12\%. It reduces the
number error from 3.1\% to 0.4\% and the CCN error from 2.0\% to
1.6\%, but it increases the speciated-mass error from 35\% to 40\%,
because the unobserved species share particles with the observed
ones. The effective sample size \citep{kish1965survey} of the tilted
weights is 98\% of that of the untilted weights. The tilted weights
no longer have the form of Eq.~(\ref{eq:bridgematch}), so we do not
tilt the populations in the main text.
Tilting toward noisy observations is not useful. With the noise of
typical instruments, it changes the number error from 5.8\% to 5.3\%
and increases the speciated-mass error from 44\% to 55\%.

\appsec{C}{Dependence on the latent size}{app:latentsize}

\begin{figure*}
  \centering
  \includegraphics[width=\textwidth]{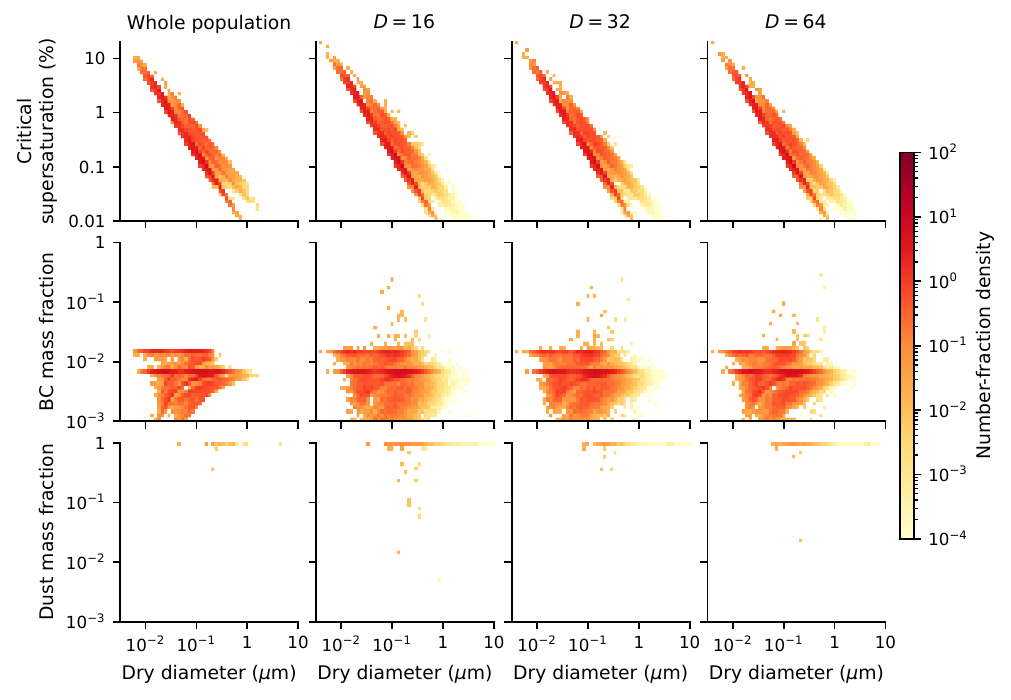}
  \caption{As Figure~\ref{fig:mixmaps}, for particle generators with
    latent sizes $D=16$, 32 and 64 (18, 34 and 66 tracers). The left
    column is an exact sample of the whole population.}
  \label{fig:dcmpmaps}
\end{figure*}

\begin{figure*}
  \centering
  \includegraphics[width=\textwidth]{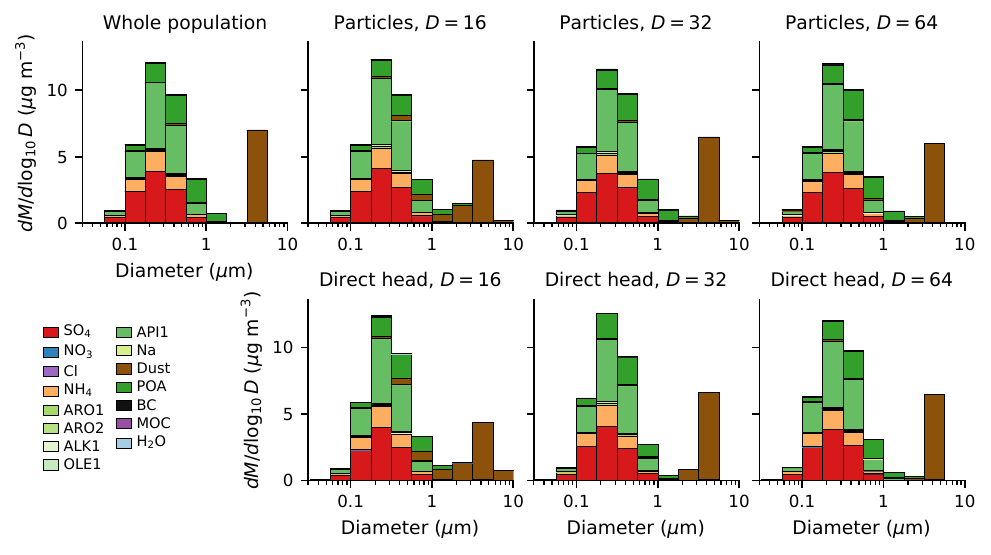}
  \caption{Speciated mass distribution of test population 15349 from
    the generated particles (top row) and from the direct head (bottom
    row), for latent sizes $D=16$, 32 and 64. The left panel is the
    whole population.}
  \label{fig:dcmpmass}
\end{figure*}

The errors of both decoders decrease from $D=16$ to $D=32$, and those
of the generated particles decrease further to $D=64$
(Table~\ref{tab:latentsize}). With $D=16$, the generated particles
spread the coarse dust mode over a wider range of sizes
(Figures~\ref{fig:dcmpmaps} and~\ref{fig:dcmpmass}), and their
speciated-mass error is 9.0\%, compared with 7.3\% for $D=32$. With
$D=32$ and 64, the generated particles reproduce the dust mode and
the two bands of black-carbon coating.

\begin{table*}
  \centering
  \small
  \begin{tabular}{rlrrrrrrrr}
    \toprule
    $D$ & Decoder & CCN & Scat. & Abs. & Frozen & \makecell[r]{Spec.\\mass} & Number & \makecell[r]{Mass\\dist.} & \makecell[r]{Bulk\\mass} \\
    \midrule
    16 & particles & 1.52 & 0.86 & 4.48 & 1.15 & 9.02 & 3.26 & 7.18 & 2.64 \\
       & direct head & 1.51 & 0.96 & 5.33 & 1.27 & 9.43 & 3.88 & 7.27 & 3.33 \\
    32 & particles & 1.33 & 0.67 & 3.98 & 0.72 & 7.31 & 2.76 & 5.98 & 1.84 \\
       & direct head & 1.23 & 0.83 & 4.86 & 0.98 & 6.93 & 3.26 & 5.27 & 2.66 \\
    64 & particles & 1.19 & 0.53 & 3.13 & 0.59 & 6.42 & 2.46 & 5.41 & 1.43 \\
       & direct head & 1.19 & 0.84 & 4.17 & 0.83 & 6.64 & 3.11 & 5.14 & 2.85 \\
    \bottomrule
  \end{tabular}
  \caption{Mean error (\%) over the test populations for latent sizes
    $D=16$, 32 and 64 (18, 34 and 66 tracers), as in
    Table~\ref{tab:accuracy}.}
  \label{tab:latentsize}
\end{table*}

\appsec{D}{Alternative choices}{app:choices}
\label{app:ablations}

We summarize here the alternatives that we tested for each part of
the method. Unless stated otherwise, each alternative is a model with
$D=32$ that differs from the model of the main text in one respect,
and its errors are means over the test populations, as in
Table~\ref{tab:accuracy}.

\emph{Species-presence model.} A categorical model, which predicts a
probability for each presence pattern seen in training, gives higher
errors of the generated particles for seven of the eight diagnostics.
For example, the absorption error is 4.6\%, compared with 4.0\%
for the autoregressive model, and the frozen-fraction error is 0.9\%,
compared with 0.7\%.

\emph{Number-weighted encoder.} With only the number-weighted branch
in the encoder, the speciated-mass error is 24\% for the generated
particles and 25\% for the direct head, compared with 7.3\% and
6.9\%.

\emph{Split of the latent state.} When the mass-weighted branch has 8
of the 32 latent variables, the speciated-mass error of the generated
particles is 8.2\%, compared with 7.3\% for the even split. When it
has 24, the particles change little, but the direct head is less
accurate for all eight diagnostics, with a number error of 3.9\%,
compared with 3.3\%. We therefore use the even split.

\emph{Training the decoders together.} A particle generator trained
alone, with its own encoder, has a speciated-mass error of 9.3\% and
an absorption error of 4.9\%, compared with 7.3\% and 4.0\% when it is
trained together with the direct head. In contrast, a direct head
trained alone is more accurate for all eight diagnostics, with a
speciated-mass error of 5.2\%, compared with 6.9\%. Training the
decoders together therefore improves the particles at some cost to
the head. With a weight of 1 instead of 10 on
the error of the head, the speciated-mass errors are 9.0\% for the
generated particles and 11.6\% for the head, compared with 7.3\% and
6.9\%.

\emph{Training on mixtures.} We decode the latent state of an
equal-volume mixture of two test populations and compare the number
distribution with that of the mixture of the two populations. Without
mixtures in training, the number error is 10.3\%, compared with 2.5\%
when the two generated populations are mixed instead. With mixtures in
training, the two errors are 4.1\% and 2.5\%.

\emph{Number of particles.} When the encoder receives $500+500$
instead of $10^4+10^4$ particles, the speciated-mass error of the
generated particles increases from 7.3\% to 7.6\% and the absorption
error from 4.0\% to 4.6\%.

\emph{Hand-designed tracers.} Number and mass concentrations in size
bins and bulk species masses are also linear in the population, so
they can also be advected and decoded by a direct head. With 12
tracers, the best such set has a speciated-mass error of 15\%,
compared with 11\% for the learned latent state. With 36 tracers in
15 size bins, its speciated-mass error is 4.6\%, which is lower than
the 6.9\% of the direct head with 34 learned tracers, but only when
its bins coincide with the bins of the error metric. When they are
shifted by half a bin, its error is 10\%.

\emph{Conditional models.} We compared flow matching with three other
models of the latent state given the observations, each decoded by
the direct head. The latent states of the 16 training populations
with the most similar observations give a speciated-mass error of
39\%, compared with 34\% for flow matching. A regression to the mean
latent state gives a single population with no spread, and its CCN
error is 3.0\%, compared with 1.6\%. A Gaussian model with diagonal
covariance fails, with a CCN error of 12\%. We also trained a
regression from the observations directly to the diagnostics, which
uses no latent state (Table~\ref{tab:training}). Its number error is 1.5\%, compared with 3.1\% for
the ensemble mean of the generated particles
(Table~\ref{tab:cond}), and its other errors are 1--14\% lower, but
it gives neither particles nor a spread.

\emph{Distribution of the particles.} For 1000 test populations, we compare 1000 generated
number-weighted particles with 1000 particles of an exact sample, in
the space of the dry diameter and the species mass fractions. The energy distance \citep{szekely2013energy} and the
Sinkhorn divergence \citep{feydy2019interpolating} are 2.1 and 1.9
times those between two exact samples.

\appsec{E}{Networks, training and observation noise}{app:latent}
\label{app:training}

\begin{table*}
  \caption{Networks and training settings. All networks are fully connected neural networks with
    SiLU activations, trained with the AdamW optimizer
    \citep{loshchilov2019decoupled} and a cosine decay of the learning
    rate from $10^{-3}$ to $10^{-5}$. The weight decay is zero for the
    encoder and decoders and $10^{-4}$ for the conditional model and
    the regression. The layers are the hidden layers.}
  \label{tab:training}
  \begin{center}
  \small
  \begin{tabular}{p{0.24\textwidth}p{0.3\textwidth}p{0.36\textwidth}}
    \toprule
    Network & Layers & Inputs \\
    \midrule
    Encoder maps $\phi$, $\psi$ & widths $30\to256\to256\to256\to D/2$
      & standardized $\log_{10}$ species masses and presence mask of one particle \\
    Presence model & context: 2 of width 256; per species: 3 of width 256
      & context: $(z,f)$; per species: the context, the presence of the preceding species and the species index \\
    Velocity field $v_\theta$ & 4 of width 512 & $(u_t,b,t,z,f)$ and a learned vector for the presence pattern \\
    Direct head & 4 of width 512 & $z$ \\
    Conditional velocity field & 4 of width 512 & the current $T$, $t$ and the observation ratios \\
    Regression from the observations & 4 of width 512 & the observation ratios \\
    \midrule
    Training & Iterations & Batch \\
    \midrule
    Encoder and decoders & $10^5$ & 64 populations, 25\% of them mixtures \\
    Conditional flow matching & $4\times10^4$ & 512 populations \\
    Regression from the observations & $6\times10^4$ & 256 populations \\
    \bottomrule
  \end{tabular}
  \end{center}
\end{table*}

The encoder, the species-presence model, the flow-matching model and
the direct head are trained on the same batches
(Table~\ref{tab:training}). For each population, the encoder receives
4000 number-weighted and 4000 mass-weighted particles, and the
particle generator is trained on 256 target particles of each
weighting. During training we add Gaussian noise with a standard
deviation of 0.05 to the latent state, and we apply an $L_2$ penalty
of $10^{-3}$ to it. We evaluate every network with an exponential
moving average of its parameters, with a decay of 0.999. We integrate
the particle generator with 32 midpoint steps and the conditional
model with 32 Euler steps. For the conditional model, we hold out 10\%
of the training scenarios and keep the parameters with the lowest
validation loss. It receives the observations as
$\log_{10}(y_c/N_{\mathrm{SMPS}}+\delta_c)$, standardized, where
$\delta_c$ is $10^{-3}$ times the training mean of
$y_c/N_{\mathrm{SMPS}}$.

The instrument-like observation noise of Section~\ref{sec:noise} is
scaled by a factor $\gamma$, with $\gamma=1$ for typical instruments. For the
SMPS-like bins, it combines a calibration factor common to all bins
(10\%), as between mobility particle size spectrometers
\citep{wiedensohler2012mobility}, an independent factor for each bin
(5\%), and counting noise. For the ACSM-like masses, it combines a
collection-efficiency factor common to all species (20\%), an
ionization-efficiency factor for each species (10\%), and additive
noise with a standard deviation of one third of the 30-minute
detection limits of \citet{ng2011aerosol}. The multiplicative
factors are lognormal with a median of one, and the percentages are
the standard deviations of their logarithms for $\gamma=1$.

\bibliographystyle{ametsocV6}
\bibliography{refs}

\end{document}